\documentclass[final,5p,times,twocolumn,sort&compress]{elsarticle}

\pdfoutput=1
\usepackage{amsmath,amssymb}
\usepackage[utf8]{inputenc}
\usepackage[T1]{fontenc}
\usepackage{hyperref}

\usepackage[dvipsnames]{xcolor}

\newcommand{\eVq}{\ensuremath{\text{eV}^2}}
\newcommand{\Dmq}{\Delta m^2}
\newcommand{\Pee}{P_{\bar{e}\bar{e}}}

\journal{Physics Letters B}

\begin{document}

\begin{frontmatter}

\title{Impact of light sterile neutrinos in JUNO and the mass ordering
determination}

\author[af1,af2,af3]{M.~C.~Gonzalez-Garcia}
\ead{concha.gonzalez-garcia@stonybrook.edu}
\affiliation[af1]{\organization={Departament de F\'isica Qu\`antica i
Astrof\'isica and Institut de Ci\`encies del Cosmos, Universitat
de Barcelona,}, \addressline={Diagonal 647,}, \postcode={E-08028},
\city={Barcelona,}, \contry={Spain}}
\affiliation[af2]{\organization={Instituci\'o Catalana de Recerca i
Estudis Avan\c{c}ats (ICREA)}, \addressline={Pg.\ Lluis Companys
23}, \postcode={E-08010}, \city={Barcelona}, \country={Spain}}
\affiliation[af3]{\oraganization={C.N.~Yang Institute for Theoretical
Physics, Stony Brook University,}, \city={Stony Brook,},
\state={NY}, \postcode={11794-3840,}, \country={USA}}

\author[af4]{Michele Maltoni}
\ead{michele.maltoni@csic.es}
\affiliation[af4]{\organization={Instituto de F\'isica Te\'orica
(IFT-CFTMAT), CSIC-UAM,}, \addressline={Calle de Nicol\'as Cabrera
13--15, Campus de Cantoblanco,}, \postcode={E-28049,},
\city={Madrid,}, \country={Spain}}

\author[af5,af6]{Jo\~ao Paulo Pinheiro}
\ead{joaopaulo.pinheiro@sjtu.edu.cn}
\affiliation[af5]{\organization={State Key Laboratory of Dark Matter
Physics, Tsung-Dao Lee Institute \& School of Physics and
Astronomy, Shanghai Jiao Tong University,},
\city={Shanghai,},\postcode={200240}, \country={China}}
\affiliation[af6]{\oraganization= {Key Laboratory for Particle
Astrophysics and Cosmology (MOE) \& Shanghai Key Laboratory for
Particle Physics and Cosmology, Shanghai Jiao Tong University,},
\city={Shanghai,}, \postcode={200240}, \country={China}}

\author[af7]{Murilo Tibana}
\ead{murilo.tibana@stonybrook.edu}
\affiliation[af7]{\organization={Physics Department, Stony Brook
University,}, \city={Stony Brook,}, \state={NY},
\postcode={11794-3840,}, \country={USA}}

\date{\today}

\begin{abstract}
We study the maximum impact of a fourth sterile neutrino state in
the determination of the $3\nu$ mass ordering obtained by the
combination of JUNO and Daya-Bay $\nu_e$ disappearance results with
those from $\nu_\mu$ disappearance at long-baseline accelerator
experiments.  To this end we first perform an analysis of JUNO (both
on its own and in combination with Daya-Bay) in a totally general
scenario with a fourth sterile neutrino state added to the
oscillating ensemble, and discuss the degeneracies that in such
model prevent reactor neutrino data to determine the mass ordering
by themselves.  We show how combination with minimal model
restrictions as well as priors from solar neutrino results --~in
particular the measurement of solar neutrino pp flux and an \emph{MSW
prior}~-- break the degeneracies and restore the sensitivity to the
ordering.  We conclude that with current results the preference for
normal ordering emerging in the $3\nu$ analysis is maintained also
in this extended scenario, but its statistical significance is
reduced below $2\sigma$.
\end{abstract}

\end{frontmatter}

\section{Introduction}
\label{sec:intro}

With less than one year of data, the Jiangmen Underground Neutrino
Observatory (JUNO)~\cite{JUNO:2025gmd, JUNO:2026tap} is having an
important impact on three-neutrino oscillation studies.  The
original goals of the experiment were the precise measurement of
$\Dmq_{21}$, $\theta_{12}$, and $\Dmq_{31}$~\cite{JUNO:2022mxj}, and
the determination of the neutrino mass ordering (MO) at more than
$3\sigma$ significance~\cite{JUNO:2015zny} via the interference effect
between fast ($\Dmq_{31}$-driven) and slow ($\Dmq_{21}$-driven)
oscillation modes~\cite{Petcov:2001sy, Choubey:2003qx}.

Their first results~\cite{JUNO:2025gmd}, obtained with just 59.1 days
of exposure, provided world-leading precision on their dominant
oscillation parameters, $\Dmq_{21}$ and $\theta_{12}$.  While the
second goal will only be attainable on a much longer time scale,
already with 207.2 days exposure~\cite{JUNO:2026tap} JUNO contributes
to the MO discrimination by favouring NO at $2.1$--$2.3\sigma$ CL
through the complementarity of their precise determination of
$|\Dmq_{31}|$ (in combination with Daya-Bay) and the corresponding
determination from $\nu_\mu/\bar{\nu}_\mu$ in long-baseline (LBL)
disappearance data.  This effect, early mentioned in
Refs.~\cite{Choubey:2003qx, deGouvea:2005hk}, was demonstrated in
detail in Ref.~\cite{Nunokawa:2005nx} (see also~\cite{Minakata:2006gq,
Blennow:2013vta, Cabrera:2020ksc, Parke:2024xre, Machado:2026shm}).

Technically, the route to draw conclusions about the MO from the JUNO
results in the $3\nu$ framework proceeds through three basic steps:
(i) it starts with a most general analysis of the JUNO spectrum without
biases from external experiments, which yields a set of
quasi-degenerate minima for $\Dmq_{3i}$; (ii) a single minimum for
each MO is then selected by the combination with the Daya-Bay (DB)
data; (iii) finally, the resulting $\Dmq_{3i}$ values from the JUNO+DB
fits are compared and combined with the corresponding ones from the
analysis of $\nu_\mu$ disappearance at LBL, and the
agreement/disagreement between both determinations in normal ordering
(NO) versus inverted ordering (IO) is quantified.

Determining the MO is an important open question in neutrino physics.
Among others, it has significant implications for neutrinoless double
beta decay searches, it can affect the neutrino mass scale relevant
for cosmology, and it is key to break existing degeneracies,
\textit{e.g.}, in leptonic CP violation~\cite{Esteban:2024eli}.  It is
therefore important to address the robustness of this ``hint'' towards
NO under the assumptions in the analysis as well as under the presence
of new physics.

With this question in focus, in this work we extend the neutrino
ensemble relevant for the oscillations in JUNO and Daya-Bay through
the inclusion of an extra sterile neutrino state, and we quantify the
possible impact of such scenario on the conclusions about the MO by
critically revisiting the steps (i)--(iii) described above.  First, in
Sec.~\ref{sec:JUNO} we perform an analysis of the 207.2-day JUNO
spectral data in a full general $4\nu$ scenario without any external
prior from other experiments, and in Sec.~\ref{sec:JUNODB} we combine
it with the Daya-Bay results.  With this we obtain the bounds that
JUNO (both by itself and in combination with Daya-Bay) imposes on the
parameter space of the most general $4\nu$ oscillating scenario.  As
we will see, such analysis allows for trivial \emph{$3\nu$-clone
solutions} where the 4th neutrino replaces one of the three
``standard'' states without further consequences in the $3\nu$
oscillation phenomenology (and therefore in the quality of the fits
used to determine the MO), but nevertheless leads to mass spectra
which cannot be easily classified as ``normal'' or ``inverted''.
These uninformative solutions, however, can be avoided by introducing
simple assumptions on the flavor composition and/or mass scale of the
4th state, so to differentiate it from the others.  Further
discrimination can be obtained through combination with data (such as
solar neutrinos) which are sensitive to neutral current interactions.
Consequently in Sec.~\ref{sec:MO} we revisit step (iii) and derive the
maximum impact of such scenarios on the MO determination when the
results from JUNO+DB (+solar) are compared and combined with those
from $\nu_\mu$ disappearance at LBL.

\section{Constraints on light sterile neutrinos from JUNO}
\label{sec:JUNO}

\begin{figure*}[t]\centering
\includegraphics[width=0.8\textwidth]{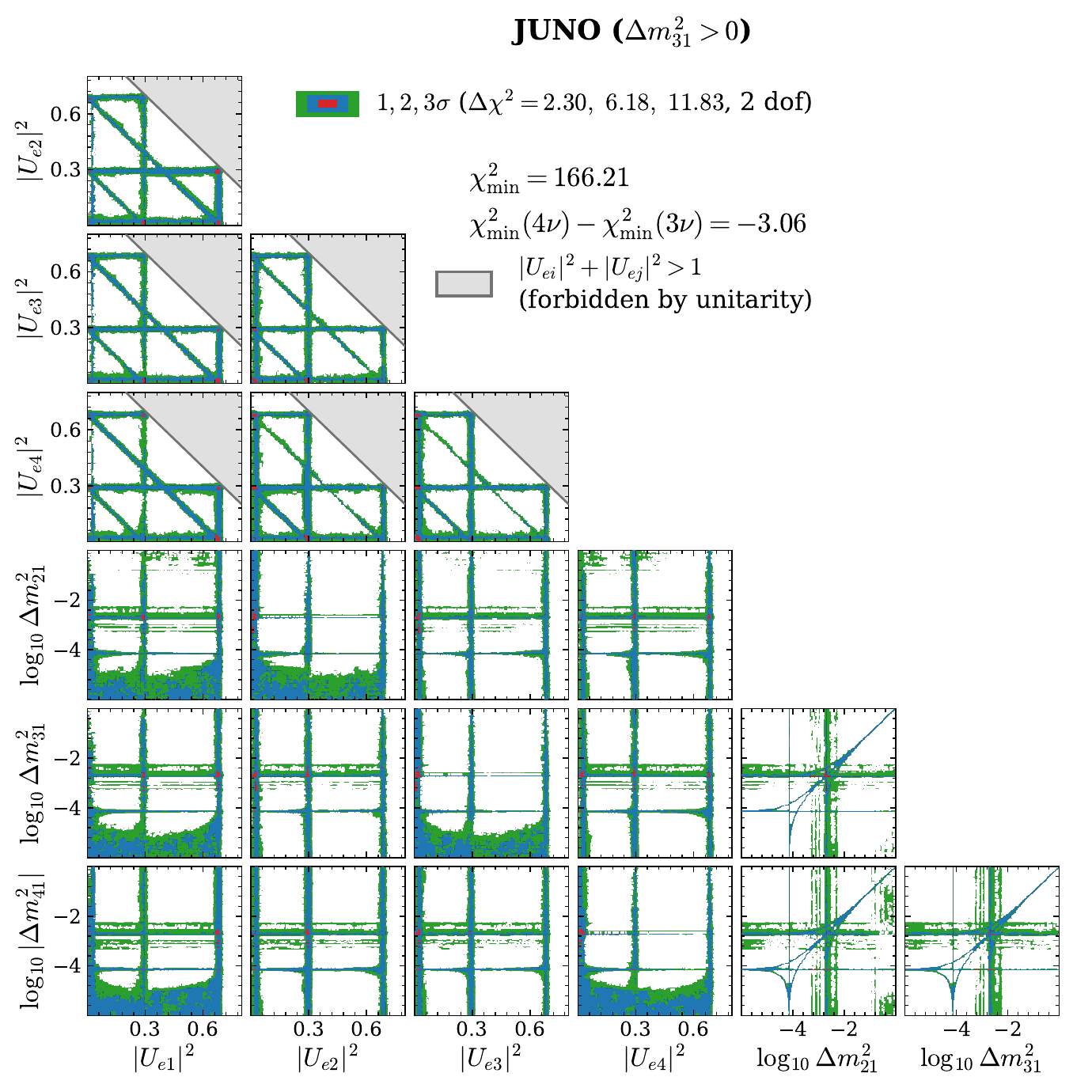}
\caption{Two-dimensional projections of the
$\Delta\chi^2_\text{$4\nu$,JUNO}$ in the $4\nu$ scenario.  The
allowed regions are shown at $1\sigma$, $2\sigma$ and $3\sigma$ (2
dof).  For the sake of concreteness these are the results obtained
for $\Dmq_{31}>0$.}
\label{fig:trijuno}
\end{figure*}

Our starting point is a scenario where we add a sterile state mixing
with the three active ones, thus allowing for a 4th mass eigenstate.
For definiteness we parametrize the mixing matrix as in
Refs.~\cite{Kopp:2013vaa, Dentler:2018sju} but with a different choice
of complex phases:
\begin{equation}
\label{eq:U4}
U = \tilde{R}_{34}\, \tilde{R}_{24}\, R_{14}\,
\tilde{R}_{23}\, R_{13}\, R_{12} \,,
\end{equation}
where $R_{ij}$ is a real rotation in the $(ij)$ plane by an angle
$\theta_{ij}$, and $\tilde{R}_{ij}$ is a complex rotation which also
contains a phase $\delta_{ij}$ (see appendix~A of
Ref.~\cite{Kopp:2013vaa} for a discussion).

Neglecting matter effects, the survival probability of reactor $\nu_e$
takes the form
\begin{multline}
\label{eq:Pee31}
\Pee^{4\nu} = c_{14}^4\,\Pee^{3\nu} + s_{14}^4
+ 2\,s_{14}^2 c_{14}^2 \sum_{i=1}^{3} P_{ei}^{3\nu}
\cos\Bigg( \frac{\Dmq_{4i}L}{2E} \Bigg)
\\
\text{with~} P_{ei}^{3\nu} \equiv |U_{ei}^{3\nu}|^2
\end{multline}
and $\Dmq_{4i} = \Dmq_{41} - \Dmq_{i1}$, $c_{ij} \equiv
\cos\theta_{ij}$ and $s_{ij} \equiv \sin\theta_{ij}$.  Since reactor
experiments are blind to non-$\nu_e$ states, and matter effects at
their energy and baseline are too weak to allow discrimination between
$\nu_{\mu/\tau}$ and $\nu_s$, even in the most general case the
$\nu_e$ survival probability only involves two additional independent
parameters, namely the mixing angle $\theta_{14}$ and a new
mass-squared splitting $\Dmq_{41}$~\cite{Girardi:2014wea}.  The
parameter space relevant for reactor neutrinos is therefore
six-dimensional, $\vec\omega_{4\nu} = (\theta_{14}, \theta_{13},
\theta_{12}, \Dmq_{41}, \Dmq_{31}, \Dmq_{21})$.  In what follows we
present our results after marginalization over the sign of
$\Dmq_{41}$.

Here we perform an analysis of the 207.2-day spectrum of JUNO in this
general $4\nu$ scenario.  Our simulation, implementation of
uncertainties, and statistical analysis follow closely those of our
$3\nu$ analysis of the 59.1-day data release in
Ref.~\cite{Esteban:2026phq}, with some small changes besides the new
data and binning.  The most relevant differences are: (a) in the
current analysis the total geoneutrino rate is unconstrained; (b) JUNO
improved its muon veto, reducing the estimated residual $^9\text{Li}
\big/ {}^8\text{He}$ background from 4.3 to 1.05 events per day before
the fit, and introduced a new cut to reject accidental coincidences;
(c) the energy resolution remained about 3.5\% but the uncertainty in
the positron energy nonlinearity was reduced from 1\% to 0.6\%.

Before diving into the details of the $4\nu$ results, it is useful to
recall what information JUNO provides in the usual $3\nu$ scenario.  A
unique feature of this experiment is that it is able to simultaneously
constrain \emph{both} the so-called solar ($\Dmq_S$) and atmospheric
($\Dmq_A$) mass-squared splittings, together with their respective
mixing angles $\theta_S$ and $\theta_A$.  Numerically we have:
\begin{equation}
\label{eq:3nupars}
\begin{gathered}
\begin{aligned}
\Dmq_S &\simeq 7.4\times 10^{-5}~\eVq, \enspace
& \sin^2\theta_S &\simeq 0.3 \text{~or~} 0.7 \,,
\\
\Dmq_A &\simeq \text{few}\times 10^{-3}~\eVq, \enspace
& \sin^2\theta_A &\simeq \text{few} \times 10^{-2}
\end{aligned}
\\
\hspace*{-5mm}
P_{ei}^{3\nu}
\equiv \Big\{ c_A^2 c_S^2,\, c_A^2 s_S^2,\, s_A^2 \Big\}
\simeq \Big\{ 0.7 \text{~or~} 0.3,~ 0.3 \text{~or~} 0.7,~
\text{few} \times 10^{-2} \Big\}
\hspace*{-5mm}
\end{gathered}
\end{equation}
where the octant ambiguity in $\theta_S$ is due to the lack of
substantial matter effects, and the $\Dmq_A$ region is actually
composed by a set of quasi-degenerate minima as mentioned in the
introduction.  In terms of the parametrization introduced in
Eqs.~\eqref{eq:U4} the $3\nu$ limit corresponds to setting
$\theta_{i4} = 0$, in which case all the $\Dmq_{4i}$ terms drop out
from Eq.~\eqref{eq:Pee31} and we are left with only four parameters,
$\vec\omega_{3\nu} = (\theta_{13}, \theta_{12}, \Dmq_{31},
\Dmq_{21})$.  The well-known $3\nu$ solution then reads $\Dmq_{21} =
\Dmq_S$ and $\Dmq_{31} = \pm \Dmq_A$ for the masses, with positive
sign for NO and negative for IO, as well as $\theta_{12} = \theta_S$
and $\theta_{13} = \theta_A$ for the mixings.

Turning now to the general $4\nu$ case, in Fig.~\ref{fig:trijuno} we
show the results of our JUNO analysis.  More precisely, this figure
displays various two-dimensional projections of the following
six-dimensional quantity:
\begin{equation}
\Delta\chi^2_\text{JUNO}(\vec\omega_{4\nu})
= \chi^2_\text{JUNO}(\vec\omega_{4\nu})
- \min_{\vec\omega'_{4\nu}}
\big[ \chi^2_\text{JUNO}(\vec\omega'_{4\nu}) \big]
\end{equation}
so that the regions are defined with respect to the best fit point in
the full $4\nu$ parameter space -- which, as explicitly written in the
legend, gives a slightly better fit than the $3\nu$ scenario (by about
$3.1$ units of $\chi^2$).  For the angular variables we have chosen to
show the dependence on the four relevant elements of the mixing matrix
$|U_{ei}|^2$, rather than the $\theta_{1i}$ angles themselves; the
reason for this is that JUNO alone cannot constrain much of the
parameter space, and the regions contain multiple minima which are
better illustrated in these variables.  Furthermore, the regions for
any ``angular'' panel ($|U_{ei}|^2$, $|U_{ej}|^2$), any ``mixed''
panel ($|U_{ei}|^2$, $\Dmq_{i1}$) or ($|U_{ei}|^2$, $\Dmq_{j1}$), and
any ``mass'' panel ($\Dmq_{i1}$, $\Dmq_{j1}$) are very similar for all
possible $i\ne j$ pairs.  This happens because we have not imposed any
restriction on the mass-squared splittings beyond the positivity of
$\Dmq_{21}$ and $\Dmq_{31}$, so the analysis includes multiple
configurations which differ simply by a relabeling of the massive
states (and are therefore physically indistinguishable).

In this respect, it is important to remark that in any oscillation
experiment, oscillations in the framework of $4\nu$ mixing with
arbitrary mass scale and mixing of the additional state are bound to
have $3\nu$-clone solutions.  These are configurations in parameter
space where the labeled 4th neutrino substitutes one of the three
massive states in some known $3\nu$ oscillation channel.  More
specifically, this occurs when the last term of Eq.~\eqref{eq:Pee31}
mimics the frequency of a conventional $3\nu$ term, so that for some $i
\in \{1,2,3\}$ the value of $\Dmq_{4i}$ is close to either the solar
splitting $\Dmq_S$ or the atmospheric one $\Dmq_A$.  We have therefore
two possible families of such solutions, which we will denote as
\emph{solar} (S) and \emph{atmospheric} (A) clones.  In our
parametrization the simplest realization happens for $i=1$ and reads:
\begin{align}
\text{(S)} &:
& |\Dmq_{41}| &= \Dmq_S,
& \theta_{14} &\simeq \theta_S \,,
& \theta_{12} &\to 0 \,,
\label{eq:degS}
\\
\text{(A)} &:
& \Dmq_{41} &= \Dmq_A,
& \theta_{14} &= \theta_A \,,
& \theta_{13} &\to 0 \,.
\label{eq:degA}
\end{align}
In (S) the fourth state $\nu_4$ takes the place of $\nu_2$ in $3\nu$
oscillations,\footnote{Notice that Eq.~\eqref{eq:degS} is only
approximate.  The full formula for the (S) clone is $\sin^2\theta_{14}
= \cos^2\theta_A \sin^2\theta_S$, $\sin^2\theta_{13} =
\sin^2\theta_A\, \big/\, (1 - \sin^2\theta_{14})$, $\theta_{12}\to 0$.
Conversely, the (A) clone in Eq.~\eqref{eq:degA} is exact.} while in
(A) it takes the place of $\nu_3$.  In the exact limits
$\theta_{12}=0$ (S) or $\theta_{13}=0$ (A) the replaced state ($\nu_2$
or $\nu_3$) is purely sterile and totally decoupled, while the other
ones can be relabeled so to recover the usual $3\nu$ mixing of active
neutrinos.  By construction such specific configurations are
indistinguishable from the standard $3\nu$ case, and consequently have
no observable effect.  Furthermore, since in our fit no hierarchy is
imposed between $\Dmq_{21}$ and $\Dmq_{31}$, additional degeneracies
appear even in the pure $3\nu$ case, associated with the freedom of
relabeling the $3\nu$ massive states themselves.  On top of this,
$3\nu$ configurations with $\Dmq_{21} \simeq \Dmq_{31} \sim \Dmq_A$
and $\Dmq_{32} \sim \Dmq_S$ are also accounted for in our scan, and
provide a valid realization of IO schemes even under the assumption
$\Dmq_{31} > 0$.

As explained above, in a clone solution a given mass eigenstate
$\nu_i$ becomes purely sterile and no longer participates in neutrino
oscillations, while the other states $\nu_j$ with $j\ne i$ arrange in
a conventional $3\nu$ configuration (up to relabeling).  When this
occurs one has $|U_{ei}|^2 \sim 0$, the other elements $|U_{ej}|^2$
form a permutation of $\big\{ P_{e1}^{3\nu},\, P_{e2}^{3\nu},\,
P_{e3}^{3\nu} \big\}$, and the specific value of $\Dmq_{i1}$ becomes
irrelevant.  This explains the appearance of horizontal and vertical
bands visible in Fig.~\ref{fig:trijuno} in panels where the irrelevant
$\Dmq_{i1}$ is displayed on an axis, located at $\big\{ 0,\,
P_{e1}^{3\nu},\, P_{e2}^{3\nu},\, P_{e3}^{3\nu} \big\}$ or $\big\{
\Dmq_S,\, \Dmq_A \big\}$ on the other axis.  The diagonal bands in the
($\Dmq_{j1}$, $\Dmq_{k1}$) panels, as well as the vertical bands at
non-zero $|U_{ej}|^2$ in the ($|U_{ej}|^2$, $\Dmq_{j1}$) panels,
correspond to the case $i=1$.  Finally, each time a pair of
eigenstates $i\ne j$ acquire the same mass (so that $\Dmq_{ji} = 0$)
they become indistinguishable and only the combination $|U_{ei}|^2 +
|U_{ej}|^2$ remains physically meaningful, leading to the appearance of
the diagonal bands in the ($|U_{ei}|^2$, $|U_{ej}|^2$) panels and of
the horizontal and vertical bands in the ($|U_{ei}|^2$, $|U_{ek}|^2$)
and ($|U_{ej}|^2$, $|U_{ek}|^2$) panels ($i\ne j\ne k$).

\begin{figure}[t]\centering
\includegraphics[width=\linewidth]{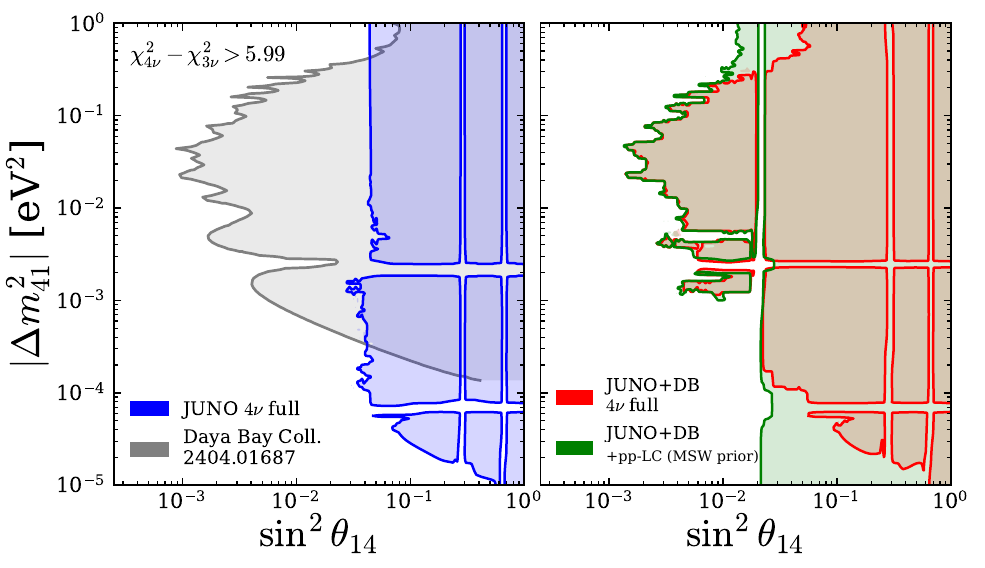}
\caption{\textbf{Left:} 95\% CL excluded region in the
($\sin^2\theta_{14}$, $\Dmq_{41}$) plane from the analysis of JUNO
207.2-day spectrum in the full $4\nu$ scenario (after
marginalization over the four undisplayed parameters).  For
comparison we show the excluded region by the Daya-Bay
collaboration in Ref.~\cite{DayaBay:2024sterile} which, however, is
obtained with external priors for $\theta_{12}$, $\Dmq_{21}$, and
$\Dmq_{31}$ (see text for details).  \textbf{Right:} 95\% CL
excluded region in the ($\sin^2\theta_{14}$, $\Dmq_{41}$) plane
from the combined analysis of JUNO+DB in the full $4\nu$ scenario
(without the Daya-Bay external priors) and imposing the constraint
from solar pp-flux with LC.}
\label{fig:95CL}
\end{figure}

A relevant feature observed in the panels of Fig.~\ref{fig:trijuno}
with a mass axis $\Dmq_{i1}$ is the appearance of several lines around
$\Dmq_{i1}\sim \Dmq_A$.  They have the same physical origin which we
have already discussed for the $3\nu$ analysis, namely that the
$\Dmq_A$ region is composed by many quasi-degenerate minima which JUNO
cannot resolve when taken by itself.
Despite this limitation, the fit still excludes some region of masses
$\Dmq_{i1}$ and mixings $\theta_{1i}$ for any choice of $i$, in
particular for ($\Dmq_{41}$, $\theta_{14}$).  We show such excluded
regions at the 95\% CL in the left panel in Fig.~\ref{fig:95CL}.  In
order to allow comparison with the results of the Daya-Bay
collaboration presented in~\cite{DayaBay:2024sterile}, here we build our
regions following the same criterion as theirs, which consists in
defining the confidence levels with respect to the standard $3\nu$
best-fit point rather than the full $4\nu$ one: $\Delta\chi^2 \equiv
\chi^2_{4\nu} - \chi^2_{3\nu} > \Delta_{95\%}$ with $\Delta_{95\%} =
5.99$.  Notice that in our parametrization $\sin^2\theta_{14} \equiv
|U_{e4}|^2$, and indeed the horizontal and vertical allowed bands
visible in this plot nicely match those of the ($|U_{e4}|^2$,
$\Dmq_{41}$) panels in Fig.~\ref{fig:trijuno}.

As already mentioned, for the sake of comparison we show in the same
panel the excluded region obtained by the Daya-Bay
collaboration~\cite{DayaBay:2024sterile}.  It is important to notice,
however, that the Daya-Bay analysis was performed in a restricted
scenario with some $3\nu$ priors.  The reason for this is that, given
the shorter baseline, Daya-Bay cannot constrain by itself the full
$4\nu$ parameter space with the three mass-squared differences left
free.  So in their analysis only $\theta_{13}$, $\theta_{14}$ and
$\Dmq_{41}$ were allowed to float freely, while $\Dmq_{32}$ was fixed
to $(2.453\pm 0.034) \times 10^{-3}~\eVq$ and the oscillation driven by
$\Dmq_{21}$ was neglected, assuming $\Dmq_{21}\ll\Dmq_{41}$.  Strictly speaking this is not
fully consistent, as this value of $\Dmq_{32}$ was obtained assuming a $3\nu$
oscillation picture.  It is possible, however, to perform a proper
combined analysis of JUNO and Daya-Bay in the full $4\nu$ scenario, as
we will describe next.

\section{Combination with Daya-Bay and the solar luminosity constraint}
\label{sec:JUNODB}

Following the strategy outlined in the introduction, we now study the
effect of the inclusion of a 4th neutrino state in the combined
analysis of JUNO and Daya-Bay data.  Our analysis of Daya-Bay follows
closely the technical details provided by the collaboration in
Ref.~\cite{DayaBay:2024sterile}.  In particular, we take advantage of the
full data release~\cite{DayaBay:2025zenodo} which accompanies the
final $3\nu$ analysis of Ref.~\cite{DayaBay:2022orm} and contains the
full dataset of events collected over 3158 days between 2011 and 2020.
For our fit we make use of the so-called ``analysis dataset'' together
with the corresponding livetimes, efficiencies and backgrounds.  We
have verified that we perfectly reproduce their excluded regions when
performing the analysis under the same restrictions.

\begin{figure*}[t]\centering
\includegraphics[width=0.8\textwidth]{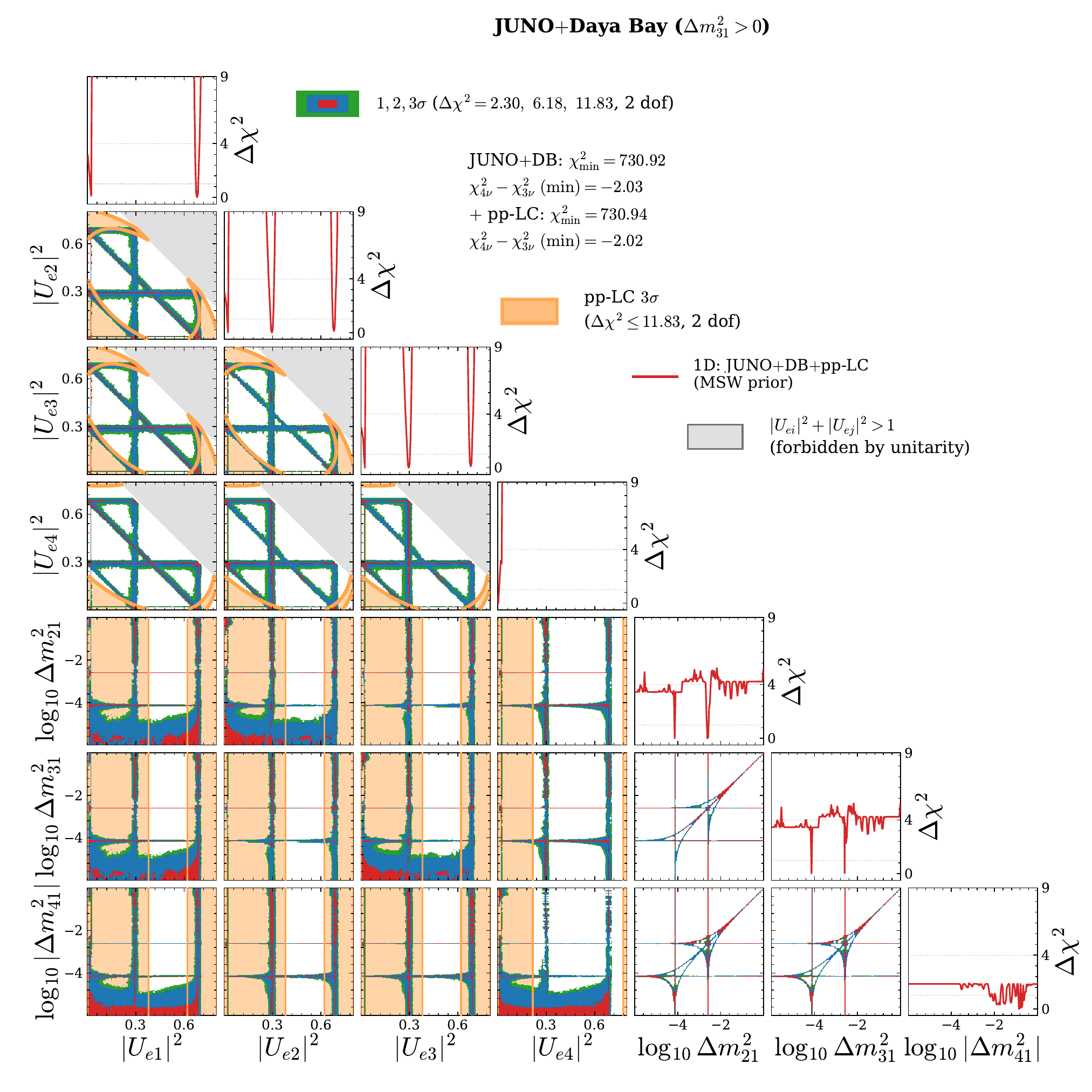}
\caption{Two-dimensional projections of the
$\Delta\chi^2_\text{$4\nu$,JUNO+DB}$ in the full $4\nu$ scenario
at $1\sigma$, $2\sigma$ and $3\sigma$ (2 dof).  We also display in
orange the two-dimensional $3\sigma$ regions compatible with the
pp-LC prior (see text for details).  The leftmost panels show the
one-dimensional projections for the combination
$\Delta\chi^2_\text{$4\nu$,JUNO+DB+ppLC}$ with the solar-MSW
prior.}
\label{fig:trijdb}
\end{figure*}

The results of our combined analysis in the full $4\nu$ scenario are
shown in Fig.~\ref{fig:trijdb}.  As can be seen the degeneracies
observed in the JUNO-only analysis are still present even after the
inclusion of Daya-Bay, however the allowed region around $\Dmq_{i1}
\sim \Dmq_A$ is now a clean line.  This is the $4\nu$ equivalent of
the unambiguous determination (up to the MO itself) of the fast
oscillation frequency which can be achieved by combining JUNO and
Daya-Bay.  Nevertheless, in the absence of further restrictions the
(S) and (A) clones are part of the allowed parameter space, and for
such configurations the quality of the fit is exactly the same as in
the $3\nu$ scenario since one of the mass eigenstates is purely
sterile and decoupled.  Yet the very presence of such state hinders
our ability to classify the given configuration as ``normal'' or
``inverted'', at least based solely on the properties of the neutrino
mass spectrum.

As seen in Eq.~\eqref{eq:3nupars}, in the $3\nu$ picture we have two
independent mass-squared splittings, $\Dmq_S$ and $\Dmq_A$, and the
experimental data clearly indicate that $\Dmq_S \ll \Dmq_A$.  In such
case any viable mass configuration corresponds to a unique mass
ordering, depending on whether the $\Dmq_S$ doublet includes the
\emph{lightest} or the \emph{heaviest} state in addition to the middle
one.  Clearly this approach fails in the presence of a fourth
neutrino: in order to meaningfully speak of mass ordering in the
context of $4\nu$ models, we need first to extend the $3\nu$
definition.  A simple way could be to discard a state and focus just
on the remaining three, but doing so in terms of our own labeling
(\textit{e.g.}, ignoring the state <<$4$>>) only works if our model
imposes a specific mass pattern, such that the splittings between
<<$4$>> and <<$i\ne 4$>> are either very large ($\Dmq_{4i} \gg \Dmq_A$
for all $i$) or very small ($\Dmq_{4i} \ll \Dmq_S$ for some $i$).
Otherwise it makes no physical sense, since these labels are just an
artifact of the parametrization~--~as the appearance of clones reminds
us.  So when working with completely free masses, as we are doing
here, one has to resort also to \emph{flavor} in order to associate
each point in parameter space with a definite MO category.

Addressing the issue in full generality goes beyond the scope of this
work.  Here we are concerned with the potentialities of JUNO, which is a
$\nu_e$ disappearance experiment, hence we want to maintain the mixing
of $\nu_e$ --~that is, the $U_{ei}$ line of the matrix defined in
Eq.~\eqref{eq:U4}~-- as general as possible.  We will instead restrict
the mixing of $\nu_{\mu/\tau}$ with $\nu_s$, by assuming that among
the four mass eigenstates there is at least one which contains neither
$\nu_\mu$ nor $\nu_\tau$ neutrino flavor.  This ``special'' state will
be labeled <<4>> and singled out in the definition of mass ordering.
In terms of the parametrization introduced in Eq.~\eqref{eq:U4}, our
ansatz corresponds to imposing $\theta_{24} = \theta_{34} = 0$, and
since these variables do not appear in the reactor survival
probability of Eq.~\eqref{eq:Pee31}, fixing them has no effect on the
results of the JUNO and JUNO+DB analysis shown in
Figs.~\ref{fig:trijuno}, \ref{fig:95CL} and~\ref{fig:trijdb}.
However, once the mixing of the 4th state with $\nu_\mu$ and
$\nu_\tau$ is restricted, it is possible to distinguish
$\nu_e\to\nu_s$ from $\nu_e \to \nu_{\mu/\tau}$ via neutral-current
measurements.

This has two main consequences.  On one side, the accelerator
long-baseline $\nu_\mu$ disappearance data are not affected by the
presence of the sterile neutrino, as we will discuss in the next
section, hence their $3\nu$ results can be imported directly into our
model without a dedicated fit.  On the other side, it is possible to
derive robust constraints on the $\theta_{1i}$ mixing angles from the
solar neutrino results of Borexino~\cite{Bellini:2011rx,
BOREXINO:2014pcl, Borexino:2017rsf, BOREXINO:2020aww,
BOREXINO:2022abl, Borexino:2023puw}.  In particular we exploit here
the observation of pp neutrinos, whose total flux is very precisely
predicted by the Standard Solar Models (SSM)~\cite{Magg:2022rxb} (with
fractional uncertainty $\sigma^\text{pp}_\text{SSM} = 5.9\times
10^{-3}$).  This is the case because the pp chain generates most of
the energy of the Sun, so in a steady-state Sun the pp flux is tied to
the photon luminosity, independently of the details of the solar
model.

The expected elastic-scattering (ES) rate of pp neutrinos in Borexino
in presence of $4\nu$ oscillations is
\begin{align}
R_\text{pp}^{4\nu} &\propto \int dE\, \Phi^\text{SSM}_\text{pp}(E)\,
\Big[ P_{ee}\, \sigma_{\nu_e e}(E)
\nonumber
\\
&+ (1-P_{ee}-P_{es})\, \sigma_{\nu_\mu e}(E) \Big]
\nonumber
\\
&= R^\text{unosc-SSM}_\text{pp}
\Big[P_{ee}+(1-P_{ee}-P_{es})\, r \Big]
\nonumber
\\
&\equiv R^\text{unosc-SSM}_\text{pp} \,
F(\theta_{12},\theta_{13},\theta_{14})
\label{eq:rate}
\end{align}
where $R^\text{unosc-SSM}_\text{pp}$ is the expected rate in the SSM
in the absence of oscillations.  Here $r \equiv \langle
\sigma_{\nu_\mu e} \rangle \mathbin{\big/} \langle \sigma_{\nu_e e}
\rangle = 0.2832$ is the ratio of the ES cross sections for $\nu_\mu$
(which is the same as $\nu_\tau$) and $\nu_e$ (different due to
contribution from the CC vertex) averaged over the pp spectrum.  In
writing Eq.~\eqref{eq:rate} we have used that pp neutrinos have energy
below 0.42~MeV, so they oscillate in the pure vacuum regime and all
the oscillation phases are fully averaged.  Hence the relevant
probabilities depend only on the mixing angles, and we have:
\begin{equation}
F(\theta_{12}, \theta_{13}, \theta_{14}) = P_{ee} + (1 - P_{ee} - P_{es})\, r
\end{equation}
with
\begin{align}
\label{eq:Ppp}
P_{ee} &= \sum_{i=1}^4 |U_{ei}|^4
= c_{14}^4\sum_{i=1}^3 \Big(P_{ei}^{3\nu}\Big)^2 + s_{14}^4 \,,
\\
P_{es} &= \sum_{i=1}^4 |U_{ei}|^2 |U_{si}|^2
= s_{14}^2 c_{14}^2 \bigg[1 + \sum_{i=1}^3 \Big(P_{ei}^{3\nu}\Big)^2
\bigg] \,.
\end{align}

Experimentally, the analysis of the Borexino spectrum in the framework
of $3\nu$ oscillations with the luminosity constraint
(LC)~\cite{Gonzalez-Garcia:2023kva} finds that
\begin{equation}
\label{eq:fpp}
\frac{\Phi_\text{pp}}{\Phi_\text{pp}^\text{SSM}} = 0.9986 \pm 0.004
\equiv \frac{R_\text{pp}^\text{OBS} \mathbin{\big/}
F(\theta_{12},\theta_{13},0)}{R_\text{pp}^\text{unosc-SSM}} \,,
\end{equation}
\textit{i.e.}, the observed rate is in full agreement with what
expected in the presence of $3\nu$ oscillations.  We incorporate this
constraint by adding a prior to the reactor analysis
\begin{equation}
\label{eq:chipp}
\chi^2_\text{ppLC} = \frac{
\Big[ 0.9986 - F(\theta_{12},\theta_{13},\theta_{14})
\mathbin{\Big/} F(\theta_{12},\theta_{13},0) \Big]^2
}{
\sigma_\text{OBS}^2 + \sigma_\text{SSM}^2\, \Big[
F(\theta_{12},\theta_{13},\theta_{14})
\mathbin{\Big/} F(\theta_{12},\theta_{13},0) \Big]^2
}
\end{equation}
where $\sigma_\text{OBS} = 0.004$.

A final ingredient for the determination of the MO is to incorporate
in our analysis the information provided by \emph{matter effects}.
This is necessary because all the datasets discussed so far involve
propagation in a near-vacuum regime, and in such case the generalized
mass-ordering degeneracy~\cite{Coloma:2016gei} holds exactly and
dictates the phenomenological equivalence (in the $3\nu$ scenario)
between MO and $\theta_{12}$ octant.  Technically we implement this
condition by identifying for each point in parameter space the $\nu_i$
and $\nu_j$ mass eigenstates containing the largest amount of $\nu_e$
flavor (\textit{i.e.}, yielding the maximum $|U_{ei}|^2 + |U_{ej}|^2$
value) and with $m_i < m_j$.  We then introduce the prior
\begin{equation}
\frac{|U_{ej}|^2}{|U_{ej}|^2+|U_{ei}|^2} <0.5 \,.
\label{eq:msw}
\end{equation}
This condition ensures that $P_{ee} < 0.5$ for high-energy ($E \gtrsim
5~\text{MeV}$) solar neutrinos for which the MSW
mechanism~\cite{Mikheyev:1985zog} is at play.  In what follows we will
refer to this condition as \emph{MSW prior}.

In Fig.~\ref{fig:trijdb} we display the $3\sigma$ regions allowed by
the pp-LC prior $\chi^2_\text{ppLC}$, as well as the resulting
one-dimensional projections of the combined
$\Delta\chi^2_\text{JUNO+DB+ppLC}$ fit with the MSW prior.  The most
relevant feature is that $\chi^2_\text{ppLC}$ penalizes the
configurations where $\nu_e$ sizably mixes with $\nu_s$ (which under
our parametrization and ansatz correspond to those with large
$|U_{e4}|^2$), hence it rules out the (S) clones.
Consequently the inclusion of the solar prior modifies the allowed
regions in the panels displaying $|U_{e4}|^2$, as well as the
one-dimensional projection for $\Dmq_{41}$.  However, we find that the
one-dimensional projection for $\Dmq_{31}$ (and similarly the one for
$\Dmq_{21}$ due to the relabeling of the $3\nu$ states) still displays
the isolated minimum around $\Dmq_{31}\sim \Dmq_A$, which is the
$4\nu$ equivalent of the $3\nu$ measurement of the fast-oscillation
frequency and which can now be compared with the corresponding value
from LBL experiments, so to quantify its impact on the MO determination as
we describe next.

\section{MO from reactor/LBL complementarity in $4\nu$}
\label{sec:MO}

\begin{figure}[h]\centering
\includegraphics[width=0.9\linewidth]{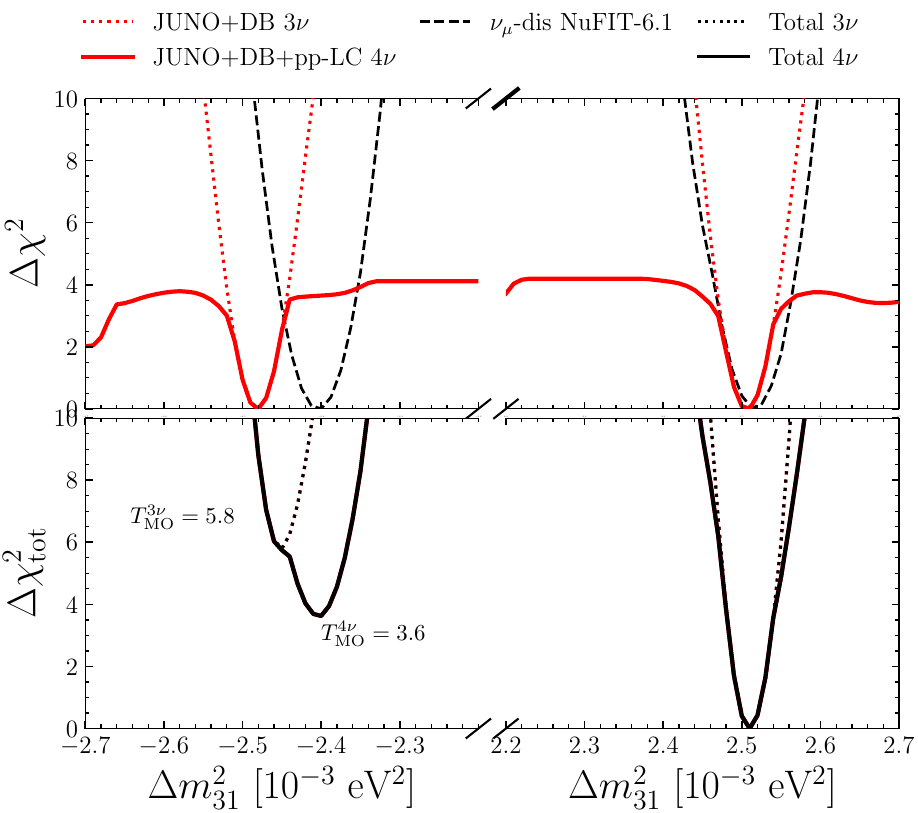}
\caption{\textbf{Top:} One-dimensional projection
$\Delta\chi^2(\Dmq_{31})$ for the combined analysis of JUNO+DB
with the solar pp-LC prior in $3\nu$ (dotted) and $4\nu$ (solid)
scenarios, for IO (left) and NO (right).  The results are shown
after marginalization over the 3 and 5 undisplayed parameters,
respectively.  The black dashed line shows the corresponding
determination from $\nu_\mu$ disappearance at LBL from
NuFIT~6.1~\cite{NuFIT61}.  \textbf{Bottom:} The combined
$\Delta\chi^2_\text{tot}(\Dmq_{31})$ for both scenarios.  The
resulting values of $T_\text{MO}$ in $3\nu$ and $4\nu$ are given
in the left panel.}
\label{fig:mo}
\end{figure}

As mentioned in the introduction, in the $3\nu$ oscillation scheme,
information on the MO can be obtained from purely vacuum oscillation
data (plus a prior on $\theta_{12}$ octant from solar matter effects)
by comparing the dominant oscillation wavelength in reactor
$\bar\nu_e$ disappearance and the corresponding disappearance of
accelerator $\nu_\mu$ at LBL experiments.  This is so because the
effective splittings measured in such $\bar\nu_e$ and $\nu_\mu$
disappearance channels are~\cite{Nunokawa:2005nx}
\begin{equation}
\label{eq:dmee_dmmm}
\begin{aligned}
\Dmq_{ee} &= c_{12}^2\,\Dmq_{31} + s_{12}^2\,\Dmq_{32},
\\
\Dmq_{\mu\mu} &\simeq s_{12}^2\,\Dmq_{31} + c_{12}^2\,\Dmq_{32}
\\
&\quad + \cos\delta_\text{CP}\, \sin2\theta_{12}\, s_{13}\,
\tan\theta_{23}\, \Dmq_{21},
\\
|\Dmq_{ee}|-|\Dmq_{\mu\mu}|
&\simeq \pm\Dmq_{21} \Big(\cos2\theta_{12}
\\
&\quad -\cos\delta_\text{CP} \, \sin2\theta_{12}\,s_{13}\,
\tan\theta_{23} \Big)
\\
&\quad\text{($+$: NO,\quad $-$: IO)},
\end{aligned}
\end{equation}
The ordering is therefore determined by three inputs: the reactor
$\Dmq_{ee}$, the accelerator $\Dmq_{\mu\mu}$, and the 1-2 parameters,
which fix the size of their difference, while the ordering fixes its
sign.  In the wrong ordering, reactor $\bar\nu_e$ and accelerator
$\nu_\mu$ data disagree on $|\Dmq_{31}|$.

From the results of the previous analysis we can now build:
\begin{equation}
\chi^2_\text{JUNO+DB+ppLC}(\Dmq_{31})
\equiv \min_{\vec\eta}\Big[
\chi^2_\text{JUNO}+\chi^2_\text{DB}+\chi^2_\text{pp}\Big] \,,
\end{equation}
where $\vec\eta = (s_{12}^2, \Dmq_{21}, s_{13}^2, s_{14}^2,
\Dmq_{41})$ and the minimization includes both signs of $\Dmq_{41}$,
and compare it for each ordering (for IO, $\chi^2_\text{JUNO+DB+ppLC}$ is
obtained as in Fig.~\ref{fig:trijdb} but with $\Dmq_{31}<0$) with the
corresponding quantity
$\chi^2_\text{$\nu_\mu$-LBL}(\Dmq_{31})$ obtained from $\nu_\mu$
disappearance at LBL.  To this aim, we notice that the condition
$\theta_{24} = \theta_{34} = 0$ implies $U_{\mu4} = 0$, hence the
accelerator probabilities in vacuum are
\begin{equation}
\label{eq:LBL}
P_{\mu\mu}^{4\nu} = P_{\mu\mu}^{3\nu}, \qquad
P_{\mu e}^{4\nu} = c_{14}^2\,P_{\mu e}^{3\nu} \,.
\end{equation}
Therefore the $\nu_\mu$ survival probability (and with it
$\Dmq_{\mu\mu}$) is unchanged, while the $\nu_\mu\to \nu_e$ appearance
probability is rescaled by $c_{14}^2$ which differs from 1 by less
than 2.7\% for the allowed $\theta_{14}$ mixing.  For the sake of
concreteness we use $\chi^2_\text{$\nu_\mu$-LBL}(\Dmq_{31})$ obtained
from the NuFIT~6.1~\cite{NuFIT61} analysis.

In the (A) clone $\nu_3$ contains no $\nu_e$, so its mass does not
enter $\Pee$ and reactor data do not determine $\Dmq_{31}$.  Since
$U_{\mu4}=0$, however, $\nu_3$ keeps the $\nu_\mu$ content of the
$3\nu$ case, so its mass still sets $\Dmq_{\mu\mu}$ and LBL data fix
$\Dmq_{31}$ also in this configuration.

The result of the comparison is shown in the upper panels in
Fig.~\ref{fig:mo}.  For reference we show the corresponding results
obtained with the $3\nu$ analysis of the reactor experiments.  From
the figure we see that in NO the reactor and $\nu_\mu$-LBL profiles
have their minima at very similar $|\Dmq_{31}|$ for both $3\nu$ and
$4\nu$ scenarios.  On the contrary, in IO $\nu_\mu$-LBL favours a
lower $|\Dmq_{31}|$, but, while for $3\nu$ the reactor $\Delta\chi^2$
rises steeply away from the minimum, in $4\nu$ it presents a plateau
in $|\Dmq_{31}|$ which leads to a dilution of the CL of the ordering
determination. The plateau is the (A) clone of Eq.~\eqref{eq:degA}.  Away from
the minimum the fit moves to $\theta_{13}\to0$, where the fast
oscillation in $\Pee$ has frequency $\Dmq_{41}$ and the reactor
spectrum no longer depends on $\Dmq_{31}$.  The pp-LC prior does not
exclude this configuration, because $|U_{e4}|^2\simeq\sin^2\theta_A$
is small, but it penalizes it, since the $\nu_e$ that oscillate into
$\nu_s$ no longer contribute to the neutral-current part of the
Borexino rate.  This raises the plateau from $\Delta\chi^2\simeq2$
without the solar prior to $\simeq4$.  This is quantified in the lower panel where we show
\begin{equation}
\chi^2_\text{tot}(\Dmq_{3\ell})
= \chi^2_\text{JUNO+DB+ppLC}(\Dmq_{31})
+ \chi^2_\text{LBL}(\Dmq_{3\ell})
\label{eq:chitot}
\end{equation}
with which we evaluate the MO discriminator
\begin{equation}
T_\text{MO} = \chi^2_\text{tot,IO,min} - \chi^2_\text{tot,NO,min} \,.
\label{eq:TMO}
\end{equation}
As seen in the figure we find that the $T_\text{MO} = 5.8$ obtained
in the $3\nu$ analysis decreases to $T_\text{MO}^{4\nu} = 3.6$ in the
presence of the 4th neutrino.

In summary, the preference for NO from the reactor/LBL complementarity
effect is maintained also in the presence of a fourth sterile
neutrino, but its statistical significance with the current data falls
below $2\sigma$.

\section{Summary}

In this letter we have studied to what degree the presence of a fourth
sterile neutrino state participating in the oscillation of reactor
antineutrinos can jeopardize the mass ordering determination obtained
by comparing the dominant oscillation wavelength in reactor
$\bar\nu_e$ disappearance, JUNO and Daya Bay at present, and the
corresponding disappearance of accelerator $\nu_\mu$ at LBL
experiments.

To quantitatively answer this question in full generality we have
performed an analysis of JUNO (both on its own and in combination with
Daya-Bay) in the most general scenario with a fourth sterile neutrino
state added to the oscillating ensemble.  The allowed parameter space,
displayed in Figs.~\ref{fig:trijuno} and~\ref{fig:trijdb} shows a
number of degeneracies associated with the freedom of relabeling the
mass eigenstates.  Still the analysis allows for constraining part of
the parameter space in the ($\sin^2\theta_{14}$, $\Dmq_{41}$) plane as
shown in Fig.~\ref{fig:95CL}.

We discussed how, without any further information, such degeneracies
would prevent the mass ordering determination.  Conversely, in
Sec.~\ref{sec:JUNODB} we have shown how performing the analysis with
some minimal priors from solar neutrino results (in particular,
accounting for the measurement of solar neutrino pp flux and the MSW
requirement) breaks the degeneracies and restores the sensitivity to
the ordering.  In addition we have derived the extended bounds on
$\Dmq_{41}$ and $\sin^2\theta_{14}$ for this case, also shown in
Fig.~\ref{fig:95CL}.

Finally in Sec.~\ref{sec:MO} we have presented a quantitative
comparison of the $\Dmq_{31}$ determination discussed in the previous
sections with that obtained from $\nu_\mu$ disappearance data of LBL
experiments (see Fig.~\ref{fig:mo}).  By using the
$\chi^2_\text{$\nu_\mu$-LBL}(\Dmq_{31})$ obtained from the
NuFIT~6.1~\cite{NuFIT61} analysis (a choice also performed by the JUNO
collaboration), we found a preference towards NO, but with a
statistical significance reduced from the $2.4\sigma$ in the $3\nu$
analysis to $1.9\sigma$ in the $4\nu$ case.

\section*{Acknowledgments}

This project is funded by USA-NSF grant PHY-25104424.  It has also
received support from the European Union's Horizon Europe research and
innovation programme under the Marie Sk{\l}odowska-Curie Staff
Exchange grant agreement 101086085 ``ASYMMETRY'', as well as grants
PID2022-\allowbreak 136224NB-\allowbreak C21, PID2022-\allowbreak
142545NB-\allowbreak C21, PID2025-\allowbreak 171019NB-\allowbreak
C21, PID2025-\allowbreak 171019NB-\allowbreak C22, ``Unit of
Excellence Maria de Maeztu'' award to the ICC-UB CEX2024-\allowbreak
001451-M, and R\&D\&I project CEX2025-\allowbreak 001574-S ``Centro de
Excelencia Severo Ochoa'' (the research presented in this publication
falls within the research line ``Particle Physics in the Standard
Model and Beyond (BSM)''), all funded by MICIU/AEI/\allowbreak
10.13039/\allowbreak 501100011033.  JPP is supported by the National
Natural Science Foundation of China (12425506 and 12375101) and the
Kuan-Cheng Wang Education Foundation.

\bibliographystyle{apsrev4-2}
\bibliography{references}

\begin{thebibliography}{32}%
\makeatletter
\providecommand \@ifxundefined [1]{%
 \@ifx{#1\undefined}
}%
\providecommand \@ifnum [1]{%
 \ifnum #1\expandafter \@firstoftwo
 \else \expandafter \@secondoftwo
 \fi
}%
\providecommand \@ifx [1]{%
 \ifx #1\expandafter \@firstoftwo
 \else \expandafter \@secondoftwo
 \fi
}%
\providecommand \natexlab [1]{#1}%
\providecommand \enquote  [1]{``#1''}%
\providecommand \bibnamefont  [1]{#1}%
\providecommand \bibfnamefont [1]{#1}%
\providecommand \citenamefont [1]{#1}%
\providecommand \href@noop [0]{\@secondoftwo}%
\providecommand \href [0]{\begingroup \@sanitize@url \@href}%
\providecommand \@href[1]{\@@startlink{#1}\@@href}%
\providecommand \@@href[1]{\endgroup#1\@@endlink}%
\providecommand \@sanitize@url [0]{\catcode `\\12\catcode `\$12\catcode
  `\&12\catcode `\#12\catcode `\^12\catcode `\_12\catcode `\%12\relax}%
\providecommand \@@startlink[1]{}%
\providecommand \@@endlink[0]{}%
\providecommand \url  [0]{\begingroup\@sanitize@url \@url }%
\providecommand \@url [1]{\endgroup\@href {#1}{\urlprefix }}%
\providecommand \urlprefix  [0]{URL }%
\providecommand \Eprint [0]{\href }%
\providecommand \doibase [0]{https://doi.org/}%
\providecommand \selectlanguage [0]{\@gobble}%
\providecommand \bibinfo  [0]{\@secondoftwo}%
\providecommand \bibfield  [0]{\@secondoftwo}%
\providecommand \translation [1]{[#1]}%
\providecommand \BibitemOpen [0]{}%
\providecommand \bibitemStop [0]{}%
\providecommand \bibitemNoStop [0]{.\EOS\space}%
\providecommand \EOS [0]{\spacefactor3000\relax}%
\providecommand \BibitemShut  [1]{\csname bibitem#1\endcsname}%
\let\auto@bib@innerbib\@empty
\bibitem [{\citenamefont {Abusleme}\ \emph {et~al.}(2025)\citenamefont
  {Abusleme} \emph {et~al.}}]{JUNO:2025gmd}%
  \BibitemOpen
  \bibfield  {author} {\bibinfo {author} {\bibfnamefont {A.}~\bibnamefont
  {Abusleme}} \emph {et~al.} (\bibinfo {collaboration} {JUNO}),\ }\href@noop {}
  {\  (\bibinfo {year} {2025})},\ \Eprint {https://arxiv.org/abs/2511.14593}
  {arXiv:2511.14593 [hep-ex]} \BibitemShut {NoStop}%
\bibitem [{\citenamefont {Adam}\ \emph {et~al.}(2026)\citenamefont {Adam} \emph
  {et~al.}}]{JUNO:2026tap}%
  \BibitemOpen
  \bibfield  {author} {\bibinfo {author} {\bibfnamefont {T.}~\bibnamefont
  {Adam}} \emph {et~al.} (\bibinfo {collaboration} {JUNO}),\ }\href@noop {} {\
  (\bibinfo {year} {2026})},\ \Eprint {https://arxiv.org/abs/2609.37895}
  {arXiv:2609.37895 [hep-ex]} \BibitemShut {NoStop}%
\bibitem [{\citenamefont {Abusleme}\ \emph {et~al.}(2022)\citenamefont
  {Abusleme} \emph {et~al.}}]{JUNO:2022mxj}%
  \BibitemOpen
  \bibfield  {author} {\bibinfo {author} {\bibfnamefont {A.}~\bibnamefont
  {Abusleme}} \emph {et~al.} (\bibinfo {collaboration} {JUNO}),\ }\href
  {https://doi.org/10.1088/1674-1137/ac8bc9} {\bibfield  {journal} {\bibinfo
  {journal} {Chin. Phys. C}\ }\textbf {\bibinfo {volume} {46}},\ \bibinfo
  {pages} {123001} (\bibinfo {year} {2022})},\ \Eprint
  {https://arxiv.org/abs/2204.13249} {arXiv:2204.13249 [hep-ex]} \BibitemShut
  {NoStop}%
\bibitem [{\citenamefont {An}\ \emph {et~al.}(2016)\citenamefont {An} \emph
  {et~al.}}]{JUNO:2015zny}%
  \BibitemOpen
  \bibfield  {author} {\bibinfo {author} {\bibfnamefont {F.}~\bibnamefont {An}}
  \emph {et~al.} (\bibinfo {collaboration} {JUNO}),\ }\href
  {https://doi.org/10.1088/0954-3899/43/3/030401} {\bibfield  {journal}
  {\bibinfo  {journal} {J. Phys. G}\ }\textbf {\bibinfo {volume} {43}},\
  \bibinfo {pages} {030401} (\bibinfo {year} {2016})},\ \Eprint
  {https://arxiv.org/abs/1507.05613} {arXiv:1507.05613 [physics.ins-det]}
  \BibitemShut {NoStop}%
\bibitem [{\citenamefont {Petcov}\ and\ \citenamefont
  {Piai}(2002)}]{Petcov:2001sy}%
  \BibitemOpen
  \bibfield  {author} {\bibinfo {author} {\bibfnamefont {S.~T.}\ \bibnamefont
  {Petcov}}\ and\ \bibinfo {author} {\bibfnamefont {M.}~\bibnamefont {Piai}},\
  }\href {https://doi.org/10.1016/S0370-2693(02)01591-5} {\bibfield  {journal}
  {\bibinfo  {journal} {Phys. Lett. B}\ }\textbf {\bibinfo {volume} {533}},\
  \bibinfo {pages} {94} (\bibinfo {year} {2002})},\ \Eprint
  {https://arxiv.org/abs/hep-ph/0112074} {arXiv:hep-ph/0112074} \BibitemShut
  {NoStop}%
\bibitem [{\citenamefont {Choubey}\ \emph {et~al.}(2003)\citenamefont
  {Choubey}, \citenamefont {Petcov},\ and\ \citenamefont
  {Piai}}]{Choubey:2003qx}%
  \BibitemOpen
  \bibfield  {author} {\bibinfo {author} {\bibfnamefont {S.}~\bibnamefont
  {Choubey}}, \bibinfo {author} {\bibfnamefont {S.~T.}\ \bibnamefont
  {Petcov}},\ and\ \bibinfo {author} {\bibfnamefont {M.}~\bibnamefont {Piai}},\
  }\href {https://doi.org/10.1103/PhysRevD.68.113006} {\bibfield  {journal}
  {\bibinfo  {journal} {Phys. Rev. D}\ }\textbf {\bibinfo {volume} {68}},\
  \bibinfo {pages} {113006} (\bibinfo {year} {2003})},\ \Eprint
  {https://arxiv.org/abs/hep-ph/0306017} {arXiv:hep-ph/0306017} \BibitemShut
  {NoStop}%
\bibitem [{\citenamefont {de~Gouvea}\ \emph {et~al.}(2005)\citenamefont
  {de~Gouvea}, \citenamefont {Jenkins},\ and\ \citenamefont
  {Kayser}}]{deGouvea:2005hk}%
  \BibitemOpen
  \bibfield  {author} {\bibinfo {author} {\bibfnamefont {A.}~\bibnamefont
  {de~Gouvea}}, \bibinfo {author} {\bibfnamefont {J.}~\bibnamefont {Jenkins}},\
  and\ \bibinfo {author} {\bibfnamefont {B.}~\bibnamefont {Kayser}},\ }\href
  {https://doi.org/10.1103/PhysRevD.71.113009} {\bibfield  {journal} {\bibinfo
  {journal} {Phys. Rev. D}\ }\textbf {\bibinfo {volume} {71}},\ \bibinfo
  {pages} {113009} (\bibinfo {year} {2005})},\ \Eprint
  {https://arxiv.org/abs/hep-ph/0503079} {arXiv:hep-ph/0503079} \BibitemShut
  {NoStop}%
\bibitem [{\citenamefont {Nunokawa}\ \emph {et~al.}(2005)\citenamefont
  {Nunokawa}, \citenamefont {Parke},\ and\ \citenamefont
  {Zukanovich~Funchal}}]{Nunokawa:2005nx}%
  \BibitemOpen
  \bibfield  {author} {\bibinfo {author} {\bibfnamefont {H.}~\bibnamefont
  {Nunokawa}}, \bibinfo {author} {\bibfnamefont {S.~J.}\ \bibnamefont
  {Parke}},\ and\ \bibinfo {author} {\bibfnamefont {R.}~\bibnamefont
  {Zukanovich~Funchal}},\ }\href {https://doi.org/10.1103/PhysRevD.72.013009}
  {\bibfield  {journal} {\bibinfo  {journal} {Phys. Rev. D}\ }\textbf {\bibinfo
  {volume} {72}},\ \bibinfo {pages} {013009} (\bibinfo {year} {2005})},\
  \Eprint {https://arxiv.org/abs/hep-ph/0503283} {hep-ph/0503283} \BibitemShut
  {NoStop}%
\bibitem [{\citenamefont {Minakata}\ \emph {et~al.}(2006)\citenamefont
  {Minakata}, \citenamefont {Nunokawa}, \citenamefont {Parke},\ and\
  \citenamefont {Zukanovich~Funchal}}]{Minakata:2006gq}%
  \BibitemOpen
  \bibfield  {author} {\bibinfo {author} {\bibfnamefont {H.}~\bibnamefont
  {Minakata}}, \bibinfo {author} {\bibfnamefont {H.}~\bibnamefont {Nunokawa}},
  \bibinfo {author} {\bibfnamefont {S.~J.}\ \bibnamefont {Parke}},\ and\
  \bibinfo {author} {\bibfnamefont {R.}~\bibnamefont {Zukanovich~Funchal}},\
  }\href {https://doi.org/10.1103/PhysRevD.74.053008} {\bibfield  {journal}
  {\bibinfo  {journal} {Phys. Rev.}\ }\textbf {\bibinfo {volume} {D74}},\
  \bibinfo {pages} {053008} (\bibinfo {year} {2006})},\ \Eprint
  {https://arxiv.org/abs/hep-ph/0607284} {arXiv:hep-ph/0607284 [hep-ph]}
  \BibitemShut {NoStop}%
\bibitem [{\citenamefont {Blennow}\ and\ \citenamefont
  {Schwetz}(2013)}]{Blennow:2013vta}%
  \BibitemOpen
  \bibfield  {author} {\bibinfo {author} {\bibfnamefont {M.}~\bibnamefont
  {Blennow}}\ and\ \bibinfo {author} {\bibfnamefont {T.}~\bibnamefont
  {Schwetz}},\ }\href {https://doi.org/10.1007/JHEP09(2013)089} {\bibfield
  {journal} {\bibinfo  {journal} {JHEP}\ }\textbf {\bibinfo {volume} {09}},\
  \bibinfo {pages} {089}},\ \Eprint {https://arxiv.org/abs/1306.3988}
  {arXiv:1306.3988 [hep-ph]} \BibitemShut {NoStop}%
\bibitem [{\citenamefont {Cabrera}\ \emph {et~al.}(2022)\citenamefont {Cabrera}
  \emph {et~al.}}]{Cabrera:2020ksc}%
  \BibitemOpen
  \bibfield  {author} {\bibinfo {author} {\bibfnamefont {A.}~\bibnamefont
  {Cabrera}} \emph {et~al.},\ }\href
  {https://doi.org/10.1038/s41598-022-09111-1} {\bibfield  {journal} {\bibinfo
  {journal} {Sci. Rep.}\ }\textbf {\bibinfo {volume} {12}},\ \bibinfo {pages}
  {5393} (\bibinfo {year} {2022})},\ \Eprint {https://arxiv.org/abs/2008.11280}
  {arXiv:2008.11280 [hep-ph]} \BibitemShut {NoStop}%
\bibitem [{\citenamefont {Parke}\ and\ \citenamefont
  {Zukanovich-Funchal}(2025)}]{Parke:2024xre}%
  \BibitemOpen
  \bibfield  {author} {\bibinfo {author} {\bibfnamefont {S.~J.}\ \bibnamefont
  {Parke}}\ and\ \bibinfo {author} {\bibfnamefont {R.}~\bibnamefont
  {Zukanovich-Funchal}},\ }\href {https://doi.org/10.1103/PhysRevD.111.013008}
  {\bibfield  {journal} {\bibinfo  {journal} {Phys. Rev. D}\ }\textbf {\bibinfo
  {volume} {111}},\ \bibinfo {pages} {013008} (\bibinfo {year} {2025})},\
  \Eprint {https://arxiv.org/abs/2404.08733} {arXiv:2404.08733 [hep-ph]}
  \BibitemShut {NoStop}%
\bibitem [{\citenamefont {Machado}\ and\ \citenamefont
  {Pinheiro}(2026)}]{Machado:2026shm}%
  \BibitemOpen
  \bibfield  {author} {\bibinfo {author} {\bibfnamefont {P.~A.~N.}\
  \bibnamefont {Machado}}\ and\ \bibinfo {author} {\bibfnamefont {J.~P.}\
  \bibnamefont {Pinheiro}},\ }\href@noop {} {\  (\bibinfo {year} {2026})},\
  \Eprint {https://arxiv.org/abs/2611.13629} {arXiv:2611.13629 [hep-ph]}
  \BibitemShut {NoStop}%
\bibitem [{\citenamefont {Esteban}\ \emph
  {et~al.}(2024{\natexlab{a}})\citenamefont {Esteban}, \citenamefont
  {Gonzalez-Garcia}, \citenamefont {Maltoni}, \citenamefont {Martinez-Soler},
  \citenamefont {Pinheiro},\ and\ \citenamefont {Schwetz}}]{Esteban:2024eli}%
  \BibitemOpen
  \bibfield  {author} {\bibinfo {author} {\bibfnamefont {I.}~\bibnamefont
  {Esteban}}, \bibinfo {author} {\bibfnamefont {M.~C.}\ \bibnamefont
  {Gonzalez-Garcia}}, \bibinfo {author} {\bibfnamefont {M.}~\bibnamefont
  {Maltoni}}, \bibinfo {author} {\bibfnamefont {I.}~\bibnamefont
  {Martinez-Soler}}, \bibinfo {author} {\bibfnamefont {J.~P.}\ \bibnamefont
  {Pinheiro}},\ and\ \bibinfo {author} {\bibfnamefont {T.}~\bibnamefont
  {Schwetz}},\ }\href {https://doi.org/10.1007/JHEP12(2024)216} {\bibfield
  {journal} {\bibinfo  {journal} {JHEP}\ }\textbf {\bibinfo {volume} {12}},\
  \bibinfo {pages} {216}},\ \Eprint {https://arxiv.org/abs/2410.05380}
  {arXiv:2410.05380 [hep-ph]} \BibitemShut {NoStop}%
\bibitem [{\citenamefont {Kopp}\ \emph {et~al.}(2013)\citenamefont {Kopp},
  \citenamefont {Machado}, \citenamefont {Maltoni},\ and\ \citenamefont
  {Schwetz}}]{Kopp:2013vaa}%
  \BibitemOpen
  \bibfield  {author} {\bibinfo {author} {\bibfnamefont {J.}~\bibnamefont
  {Kopp}}, \bibinfo {author} {\bibfnamefont {P.~A.~N.}\ \bibnamefont
  {Machado}}, \bibinfo {author} {\bibfnamefont {M.}~\bibnamefont {Maltoni}},\
  and\ \bibinfo {author} {\bibfnamefont {T.}~\bibnamefont {Schwetz}},\ }\href
  {https://doi.org/10.1007/JHEP05(2013)050} {\bibfield  {journal} {\bibinfo
  {journal} {JHEP}\ }\textbf {\bibinfo {volume} {05}},\ \bibinfo {pages}
  {050}},\ \Eprint {https://arxiv.org/abs/1303.3011} {arXiv:1303.3011 [hep-ph]}
  \BibitemShut {NoStop}%
\bibitem [{\citenamefont {Dentler}\ \emph {et~al.}(2018)\citenamefont
  {Dentler}, \citenamefont {Hern\'andez-Cabezudo}, \citenamefont {Kopp},
  \citenamefont {Machado}, \citenamefont {Maltoni}, \citenamefont
  {Martinez-Soler},\ and\ \citenamefont {Schwetz}}]{Dentler:2018sju}%
  \BibitemOpen
  \bibfield  {author} {\bibinfo {author} {\bibfnamefont {M.}~\bibnamefont
  {Dentler}}, \bibinfo {author} {\bibfnamefont {A.}~\bibnamefont
  {Hern\'andez-Cabezudo}}, \bibinfo {author} {\bibfnamefont {J.}~\bibnamefont
  {Kopp}}, \bibinfo {author} {\bibfnamefont {P.~A.~N.}\ \bibnamefont
  {Machado}}, \bibinfo {author} {\bibfnamefont {M.}~\bibnamefont {Maltoni}},
  \bibinfo {author} {\bibfnamefont {I.}~\bibnamefont {Martinez-Soler}},\ and\
  \bibinfo {author} {\bibfnamefont {T.}~\bibnamefont {Schwetz}},\ }\href
  {https://doi.org/10.1007/JHEP08(2018)010} {\bibfield  {journal} {\bibinfo
  {journal} {JHEP}\ }\textbf {\bibinfo {volume} {08}},\ \bibinfo {pages}
  {010}},\ \Eprint {https://arxiv.org/abs/1803.10661} {arXiv:1803.10661
  [hep-ph]} \BibitemShut {NoStop}%
\bibitem [{\citenamefont {Girardi}\ \emph {et~al.}(2014)\citenamefont
  {Girardi}, \citenamefont {Meloni}, \citenamefont {Ohlsson}, \citenamefont
  {Zhang},\ and\ \citenamefont {Zhou}}]{Girardi:2014wea}%
  \BibitemOpen
  \bibfield  {author} {\bibinfo {author} {\bibfnamefont {I.}~\bibnamefont
  {Girardi}}, \bibinfo {author} {\bibfnamefont {D.}~\bibnamefont {Meloni}},
  \bibinfo {author} {\bibfnamefont {T.}~\bibnamefont {Ohlsson}}, \bibinfo
  {author} {\bibfnamefont {H.}~\bibnamefont {Zhang}},\ and\ \bibinfo {author}
  {\bibfnamefont {S.}~\bibnamefont {Zhou}},\ }\href
  {https://doi.org/10.1007/JHEP08(2014)057} {\bibfield  {journal} {\bibinfo
  {journal} {JHEP}\ }\textbf {\bibinfo {volume} {08}},\ \bibinfo {pages}
  {057}},\ \Eprint {https://arxiv.org/abs/1405.6540} {1405.6540} \BibitemShut
  {NoStop}%
\bibitem [{\citenamefont {Esteban}\ \emph {et~al.}(2026)\citenamefont
  {Esteban}, \citenamefont {Gonzalez-Garcia}, \citenamefont {Maltoni},
  \citenamefont {Martinez-Soler}, \citenamefont {Pinheiro},\ and\ \citenamefont
  {Schwetz}}]{Esteban:2026phq}%
  \BibitemOpen
  \bibfield  {author} {\bibinfo {author} {\bibfnamefont {I.}~\bibnamefont
  {Esteban}}, \bibinfo {author} {\bibfnamefont {M.~C.}\ \bibnamefont
  {Gonzalez-Garcia}}, \bibinfo {author} {\bibfnamefont {M.}~\bibnamefont
  {Maltoni}}, \bibinfo {author} {\bibfnamefont {I.}~\bibnamefont
  {Martinez-Soler}}, \bibinfo {author} {\bibfnamefont {J.~P.}\ \bibnamefont
  {Pinheiro}},\ and\ \bibinfo {author} {\bibfnamefont {T.}~\bibnamefont
  {Schwetz}},\ }\href {https://doi.org/10.1007/JHEP04(2026)089} {\bibfield
  {journal} {\bibinfo  {journal} {JHEP}\ }\textbf {\bibinfo {volume} {04}},\
  \bibinfo {pages} {089}},\ \Eprint {https://arxiv.org/abs/2601.09791}
  {arXiv:2601.09791 [hep-ph]} \BibitemShut {NoStop}%
\bibitem [{\citenamefont {{Daya Bay Collaboration}}\ \emph
  {et~al.}(2024)\citenamefont {{Daya Bay Collaboration}}, \citenamefont {An}
  \emph {et~al.}}]{DayaBay:2024sterile}%
  \BibitemOpen
  \bibfield  {author} {\bibinfo {author} {\bibnamefont {{Daya Bay
  Collaboration}}}, \bibinfo {author} {\bibfnamefont {F.~P.}\ \bibnamefont
  {An}}, \emph {et~al.},\ }\href
  {https://doi.org/10.1103/PhysRevLett.133.051801} {\bibfield  {journal}
  {\bibinfo  {journal} {Phys. Rev. Lett.}\ }\textbf {\bibinfo {volume} {133}},\
  \bibinfo {pages} {051801} (\bibinfo {year} {2024})},\ \Eprint
  {https://arxiv.org/abs/2404.01687} {2404.01687} \BibitemShut {NoStop}%
\bibitem [{\citenamefont {{Daya Bay
  Collaboration}}(2025)}]{DayaBay:2025zenodo}%
  \BibitemOpen
  \bibfield  {author} {\bibinfo {author} {\bibnamefont {{Daya Bay
  Collaboration}}},\ }\href {https://doi.org/10.5281/zenodo.17587229} {\bibinfo
  {title} {Full data release of the daya bay reactor neutrino experiment}}
  (\bibinfo {year} {2025})\BibitemShut {NoStop}%
\bibitem [{\citenamefont {{Daya Bay Collaboration}}\ \emph
  {et~al.}(2023)\citenamefont {{Daya Bay Collaboration}}, \citenamefont {An}
  \emph {et~al.}}]{DayaBay:2022orm}%
  \BibitemOpen
  \bibfield  {author} {\bibinfo {author} {\bibnamefont {{Daya Bay
  Collaboration}}}, \bibinfo {author} {\bibfnamefont {F.~P.}\ \bibnamefont
  {An}}, \emph {et~al.},\ }\href
  {https://doi.org/10.1103/PhysRevLett.130.161802} {\bibfield  {journal}
  {\bibinfo  {journal} {Phys. Rev. Lett.}\ }\textbf {\bibinfo {volume} {130}},\
  \bibinfo {pages} {161802} (\bibinfo {year} {2023})},\ \Eprint
  {https://arxiv.org/abs/2211.14988} {2211.14988} \BibitemShut {NoStop}%
\bibitem [{\citenamefont {Bellini}\ \emph {et~al.}(2011)\citenamefont {Bellini}
  \emph {et~al.}}]{Bellini:2011rx}%
  \BibitemOpen
  \bibfield  {author} {\bibinfo {author} {\bibfnamefont {G.}~\bibnamefont
  {Bellini}} \emph {et~al.} (\bibinfo {collaboration} {Borexino}),\ }\href
  {https://doi.org/10.1103/PhysRevLett.107.141302} {\bibfield  {journal}
  {\bibinfo  {journal} {Phys. Rev. Lett.}\ }\textbf {\bibinfo {volume} {107}},\
  \bibinfo {pages} {141302} (\bibinfo {year} {2011})},\ \Eprint
  {https://arxiv.org/abs/1104.1816} {arXiv:1104.1816 [hep-ex]} \BibitemShut
  {NoStop}%
\bibitem [{\citenamefont {Bellini}\ \emph {et~al.}(2014)\citenamefont {Bellini}
  \emph {et~al.}}]{BOREXINO:2014pcl}%
  \BibitemOpen
  \bibfield  {author} {\bibinfo {author} {\bibfnamefont {G.}~\bibnamefont
  {Bellini}} \emph {et~al.} (\bibinfo {collaboration} {BOREXINO}),\ }\href
  {https://doi.org/10.1038/nature13702} {\bibfield  {journal} {\bibinfo
  {journal} {Nature}\ }\textbf {\bibinfo {volume} {512}},\ \bibinfo {pages}
  {383} (\bibinfo {year} {2014})}\BibitemShut {NoStop}%
\bibitem [{\citenamefont {Agostini}\ \emph {et~al.}(2019)\citenamefont
  {Agostini} \emph {et~al.}}]{Borexino:2017rsf}%
  \BibitemOpen
  \bibfield  {author} {\bibinfo {author} {\bibfnamefont {M.}~\bibnamefont
  {Agostini}} \emph {et~al.} (\bibinfo {collaboration} {Borexino}),\ }\href
  {https://doi.org/10.1103/PhysRevD.100.082004} {\bibfield  {journal} {\bibinfo
   {journal} {Phys. Rev. D}\ }\textbf {\bibinfo {volume} {100}},\ \bibinfo
  {pages} {082004} (\bibinfo {year} {2019})},\ \Eprint
  {https://arxiv.org/abs/1707.09279} {arXiv:1707.09279 [hep-ex]} \BibitemShut
  {NoStop}%
\bibitem [{\citenamefont {Agostini}\ \emph {et~al.}(2020)\citenamefont
  {Agostini} \emph {et~al.}}]{BOREXINO:2020aww}%
  \BibitemOpen
  \bibfield  {author} {\bibinfo {author} {\bibfnamefont {M.}~\bibnamefont
  {Agostini}} \emph {et~al.} (\bibinfo {collaboration} {Borexino}),\ }\href
  {https://doi.org/10.1038/s41586-020-2934-0} {\bibfield  {journal} {\bibinfo
  {journal} {Nature}\ }\textbf {\bibinfo {volume} {587}},\ \bibinfo {pages}
  {577} (\bibinfo {year} {2020})},\ \Eprint {https://arxiv.org/abs/2006.15115}
  {arXiv:2006.15115 [hep-ex]} \BibitemShut {NoStop}%
\bibitem [{\citenamefont {Appel}\ \emph {et~al.}(2022)\citenamefont {Appel}
  \emph {et~al.}}]{BOREXINO:2022abl}%
  \BibitemOpen
  \bibfield  {author} {\bibinfo {author} {\bibfnamefont {S.}~\bibnamefont
  {Appel}} \emph {et~al.} (\bibinfo {collaboration} {Borexino}),\ }\href
  {https://doi.org/10.1103/PhysRevLett.129.252701} {\bibfield  {journal}
  {\bibinfo  {journal} {Phys. Rev. Lett.}\ }\textbf {\bibinfo {volume} {129}},\
  \bibinfo {pages} {252701} (\bibinfo {year} {2022})},\ \Eprint
  {https://arxiv.org/abs/2205.15975} {arXiv:2205.15975 [hep-ex]} \BibitemShut
  {NoStop}%
\bibitem [{\citenamefont {Basilico}\ \emph {et~al.}(2023)\citenamefont
  {Basilico} \emph {et~al.}}]{Borexino:2023puw}%
  \BibitemOpen
  \bibfield  {author} {\bibinfo {author} {\bibfnamefont {D.}~\bibnamefont
  {Basilico}} \emph {et~al.} (\bibinfo {collaboration} {Borexino}),\
  }\href@noop {} {\  (\bibinfo {year} {2023})},\ \Eprint
  {https://arxiv.org/abs/2307.14636} {arXiv:2307.14636 [hep-ex]} \BibitemShut
  {NoStop}%
\bibitem [{\citenamefont {Magg}\ \emph {et~al.}(2022)\citenamefont {Magg},
  \citenamefont {Bergemann}, \citenamefont {Serenelli} \emph
  {et~al.}}]{Magg:2022rxb}%
  \BibitemOpen
  \bibfield  {author} {\bibinfo {author} {\bibfnamefont {E.}~\bibnamefont
  {Magg}}, \bibinfo {author} {\bibfnamefont {M.}~\bibnamefont {Bergemann}},
  \bibinfo {author} {\bibfnamefont {A.}~\bibnamefont {Serenelli}}, \emph
  {et~al.},\ }\href {https://doi.org/10.1051/0004-6361/202142971} {\bibfield
  {journal} {\bibinfo  {journal} {Astron. Astrophys.}\ }\textbf {\bibinfo
  {volume} {661}},\ \bibinfo {pages} {A140} (\bibinfo {year} {2022})},\ \Eprint
  {https://arxiv.org/abs/2203.02255} {2203.02255} \BibitemShut {NoStop}%
\bibitem [{\citenamefont {Gonzalez-Garcia}\ \emph {et~al.}(2024)\citenamefont
  {Gonzalez-Garcia}, \citenamefont {Maltoni}, \citenamefont {Pinheiro},\ and\
  \citenamefont {Serenelli}}]{Gonzalez-Garcia:2023kva}%
  \BibitemOpen
  \bibfield  {author} {\bibinfo {author} {\bibfnamefont {M.~C.}\ \bibnamefont
  {Gonzalez-Garcia}}, \bibinfo {author} {\bibfnamefont {M.}~\bibnamefont
  {Maltoni}}, \bibinfo {author} {\bibfnamefont {J.~a.~P.}\ \bibnamefont
  {Pinheiro}},\ and\ \bibinfo {author} {\bibfnamefont {A.~M.}\ \bibnamefont
  {Serenelli}},\ }\href {https://doi.org/10.1007/JHEP02(2024)064} {\bibfield
  {journal} {\bibinfo  {journal} {JHEP}\ }\textbf {\bibinfo {volume} {02}},\
  \bibinfo {pages} {064}},\ \Eprint {https://arxiv.org/abs/2311.16226}
  {2311.16226} \BibitemShut {NoStop}%
\bibitem [{\citenamefont {Coloma}\ and\ \citenamefont
  {Schwetz}(2016)}]{Coloma:2016gei}%
  \BibitemOpen
  \bibfield  {author} {\bibinfo {author} {\bibfnamefont {P.}~\bibnamefont
  {Coloma}}\ and\ \bibinfo {author} {\bibfnamefont {T.}~\bibnamefont
  {Schwetz}},\ }\href {https://doi.org/10.1103/PhysRevD.94.055005} {\bibfield
  {journal} {\bibinfo  {journal} {Phys. Rev. D}\ }\textbf {\bibinfo {volume}
  {94}},\ \bibinfo {pages} {055005} (\bibinfo {year} {2016})},\ \bibinfo {note}
  {[Erratum: Phys.Rev.D 95, 079903 (2017)]},\ \Eprint
  {https://arxiv.org/abs/1604.05772} {arXiv:1604.05772 [hep-ph]} \BibitemShut
  {NoStop}%
\bibitem [{\citenamefont {Mikheyev}\ and\ \citenamefont
  {Smirnov}(1985)}]{Mikheyev:1985zog}%
  \BibitemOpen
  \bibfield  {author} {\bibinfo {author} {\bibfnamefont {S.~P.}\ \bibnamefont
  {Mikheyev}}\ and\ \bibinfo {author} {\bibfnamefont {A.~Y.}\ \bibnamefont
  {Smirnov}},\ }\href@noop {} {\bibfield  {journal} {\bibinfo  {journal} {Sov.
  J. Nucl. Phys.}\ }\textbf {\bibinfo {volume} {42}},\ \bibinfo {pages} {913}
  (\bibinfo {year} {1985})}\BibitemShut {NoStop}%
\bibitem [{\citenamefont {Esteban}\ \emph
  {et~al.}(2024{\natexlab{b}})\citenamefont {Esteban}, \citenamefont
  {Gonzalez-Garcia}, \citenamefont {Maltoni}, \citenamefont {Martinez-Soler},
  \citenamefont {Pinheiro},\ and\ \citenamefont {Schwetz}}]{NuFIT61}%
  \BibitemOpen
  \bibfield  {author} {\bibinfo {author} {\bibfnamefont {I.}~\bibnamefont
  {Esteban}}, \bibinfo {author} {\bibfnamefont {M.~C.}\ \bibnamefont
  {Gonzalez-Garcia}}, \bibinfo {author} {\bibfnamefont {M.}~\bibnamefont
  {Maltoni}}, \bibinfo {author} {\bibfnamefont {I.}~\bibnamefont
  {Martinez-Soler}}, \bibinfo {author} {\bibfnamefont {J.~a.~P.}\ \bibnamefont
  {Pinheiro}},\ and\ \bibinfo {author} {\bibfnamefont {T.}~\bibnamefont
  {Schwetz}},\ }\href {https://doi.org/10.1007/JHEP12(2024)216} {\bibfield
  {journal} {\bibinfo  {journal} {JHEP}\ }\textbf {\bibinfo {volume} {12}},\
  \bibinfo {pages} {216}},\ \bibinfo {note} {{NuFIT} 6.1 results available at
  \url{http://www.nu-fit.org}},\ \Eprint {https://arxiv.org/abs/2410.05380}
  {2410.05380} \BibitemShut {NoStop}%
\end{thebibliography}%

\end{document}